\pdfoutput=1
\documentclass[letterpaper]{article}
\usepackage[T1]{fontenc}

\usepackage{geometry}
\usepackage{setspace}

\usepackage[numbers,square,sort&compress]{natbib}

\usepackage{graphicx}
\usepackage{float}
\usepackage{booktabs}
\newfloat{scheme}{htbp}{los}
\floatname{scheme}{Scheme}
\floatname{chart}{Chart}
\newfloat{graph}{htbp}{loh}

\usepackage{chemformula}
\usepackage[version = 4]{mhchem}
\usepackage{siunitx}
\usepackage{authblk}
\author[1,2]{D-C. Nguyen}
\author[1,3]{R. Ranecki}
\author[1,2]{J. Lee}
\author[1,2,4]{S. Oh}
\author[1,2]{J. Park}
\author[1,2]{H. Kang}
\author[1,3]{P. Josse}
\author[1,3]{C. Hommel}
\author[1,3]{L. Spree}
\author[1,3]{F. H. Cho*}
\author[1,2]{F. Donati*}

\affil[1]{Center for Quantum Nanoscience (QNS), Institute for Basic Science (IBS), Seoul, Republic of Korea}
\affil[2]{Department of Physics, Ewha Womans University, Seoul, Republic of Korea}
\affil[3]{Ewha Womans University, Seoul, Republic of Korea}
\affil[4]{The Clarendon Laboratory, Department of Physics, University of Oxford, Oxford OX1 3PU, UK}

\title{Microstrip Resonators with Single-Crystalline Metal Surfaces for Surface-Ensemble Electron Spin Resonance}
\date{*Email: donati.fabio@qns.science, franklin.h.cho@qns.science}

\usepackage{hyperref}

\begin{document}

\maketitle

\begin{abstract}
  Molecular spin systems provide chemically tunable electronic spin states that are attractive for quantum and spin-based technologies, but their properties can be strongly modified by interactions with supporting surfaces. Direct spin characterization at structurally and chemically well-defined interfaces therefore requires a measurement platform that combines surface sensitivity with compatibility with ultrahigh-vacuum (UHV) preparation. Here, we develop microstrip resonators with single-crystalline metal surfaces for surface-ensemble electron spin resonance (ESR). Cu(111) microstrip resonators are grown on c-plane sapphire, and the growth and surface-preparation conditions are optimized to obtain extended atomically ordered terraces while preserving microwave performance. We show that conventional surface-cleaning procedures can substantially degrade the resonator quality factor, whereas vacuum transfer and mild \textit{in situ} preparation retain quality factors of approximately 80 together with a well-defined Cu(111) surface. The accessible interface chemistry is further expanded by preparing crystalline Ag(111) and Au(111) overlayers on Cu(111) resonators without compromising their microwave performance. The platform is demonstrated through ESR measurements of \textit{in situ}-prepared ultrathin films of yttrium bisphthalocyanine (\ch{YPc2}), enabling molecular spin behavior to be compared across controlled metallic interfaces. This approach integrates surface-science preparation and characterization with ensemble magnetic resonance, providing a versatile platform for spin-resolved studies of molecular and low-dimensional materials at well-defined interfaces.
\end{abstract}

\section*{Keywords}

molecular spin qubits, yttrium-phthalocyanine, surface-science, microwave resonator

\section{1. Introduction}

Magnetic atoms and molecules on surfaces are promising platforms for quantum technologies owing to their tunable spin properties, atomic-scale addressability, and potential for integration into solid-state architectures \cite{gaita-arinoMolecularSpinsQuantum2019}. Their application as quantum bits and nanoscale sensors requires precise control of their spin states and a detailed understanding of spin relaxation and decoherence. In surface-supported systems, these properties can be strongly influenced by interactions with the substrate, making direct characterization of spin states at well-defined interfaces essential.

The spin properties and coherent dynamics of surface-supported atoms and molecules have been investigated using local-probe techniques, most notably electron spin resonance combined with scanning tunneling microscopy (ESR-STM) \cite{baumannElectronParamagneticResonance2015,baeEnhancedQuantumCoherence2018,willkeProbingQuantumCoherence2018,yangCoherentSpinManipulation2019,willkeCoherentSpinControlSingle2021,veldmanFreeCoherentEvolution2021,wangUniversalQuantumControl2023,wangAtomicscaleMultiqubitPlatform2023} and, more recently, atomic force microscopy (ESR-AFM) \cite{selliesElectronSpinResonance2025,selliesSinglemoleculeElectronSpin2023}. These approaches provide exceptional spatial resolution and have enabled ESR measurements down to the single-atom and single-molecule level. However, their intrinsically local character and experimental complexity make systematic studies of larger spin ensembles, collective phenomena, and extended molecular architectures challenging. This motivates complementary approaches that combine the surface sensitivity required for low-dimensional spin systems with the versatility and well-established capabilities of ensemble magnetic resonance.

Ensemble ESR offers a complementary approach for probing collective spin properties and coherent dynamics in surface-supported molecular systems, but its implementation under well-defined surface conditions remains challenging. Conventional ESR instrumentation is generally incompatible with ultrahigh-vacuum (UHV) environments and \textit{in situ} surface preparation, preventing direct measurements on atomically clean and structurally controlled interfaces. Previous UHV-compatible ESR implementations have largely relied on conventional three-dimensional microwave cavities and Fabry-Pérot configuration \cite{umedaElectronSpinResonance2001,nilgesUHVESRCremsee1981,nilgesUltrahighVacuumESR1980,rockerHighFieldElectron2014}.  Although such approaches have demonstrated sufficient sensitivity to detect paramagnetic species adsorbed on well-defined surfaces, including isolated Au adatoms and surface oxygen vacancies in \ch{MgO} films \cite{yulikovBindingSingleGold2006,sterrerGeometricCharacterizationSingly2005}, their implementation has primarily focused on continuous-wave ESR spectroscopy. Integrating UHV-compatible surface preparation with cryogenic operation and advanced pulsed-ESR protocols remains technically challenging, particularly for coherent spin manipulation and investigations of molecular spin dynamics.

To address these requirements, a custom UHV-compatible X-band ESR spectrometer based on a planar half-wavelength ($\lambda/2$) microstrip resonator was recently developed \cite{choContinuouswavePulsedXband2024}. The resonator consists of an epitaxial Cu strip grown on single-crystalline sapphire \ch{Al2O3} and concentrates the microwave magnetic field, $B_{1}$, near the surface, enabling efficient excitation of surface-supported spins. Operating down to 10 K, the platform supports both continuous-wave (CW) and pulsed ESR techniques, including dynamical decoupling and electron–nuclear double resonance (ENDOR), thereby enabling sensitive detection and coherent characterization of low-dimensional spin systems. Using an \textit{ex situ}-prepared resonator, a spin sensitivity of 2.6 $\times$ $10^{11}$ spins $\mathrm{G}^{-1}\,\mathrm{Hz}^{-1/2}$ was previously demonstrated at 15 K for a 4-nm-thick film of yttrium bis(phthalocyanine) (\ch{YPc2}) \cite{choContinuouswavePulsedXband2024}. This performance indicates that the microstrip architecture can reach the sensitivity regime required for ESR measurements of molecular monolayers.

Exploiting this sensitivity for molecules adsorbed on well-defined surfaces, however, requires the resonator itself to withstand \textit{in situ} surface preparation and molecular deposition. The procedures required to obtain atomically clean and ordered metal surfaces can alter the electrical and structural properties of the resonator, thereby degrading its microwave quality factor, $Q$, and ultimately its ESR sensitivity. Whether a high-quality single-crystalline Cu(111) surface can be prepared while retaining sufficient resonator performance for surface-sensitive ESR has not yet been systematically established. Moreover, extending this concept to other well-defined metal surfaces would broaden the range of molecule–substrate interfaces accessible to ESR and enable systematic studies of substrate-dependent spin properties.

Here, we address these challenges by developing and characterizing single-crystalline Cu(111) microstrip resonators compatible with \textit{in situ} surface preparation and molecular deposition. We establish a preparation protocol that preserves the microwave performance of the resonator while producing a clean and crystallographically ordered Cu(111) surface. Surface order and chemical cleanliness are characterized \textit{in situ} by low-energy electron diffraction (LEED) and Auger electron spectroscopy (AES), while the surface morphology is examined by atomic force microscopy (AFM) and scanning tunneling microscopy (STM). Resonator performance is evaluated through reflection ($S_{11}$) measurements using a vector network analyzer (VNA), allowing changes in the resonance characteristics and quality factor to be tracked throughout the preparation process. Using \ch{YPc2} as a molecular spin probe, we then evaluate different resonator and surface configurations by CW ESR and investigate the influence of molecule–substrate interactions on the observed spin response. Finally, Ag(111) and Au(111) overlayers grown on Cu(111) are explored as alternative resonator surfaces, expanding the platform to a broader range of well-defined molecule–metal interfaces. Together, these developments bridge conventional surface-science preparation and surface-sensitive ensemble ESR, providing a platform for investigating molecular and low-dimensional spin systems directly at controlled interfaces.

\section{2.Results and Discussion}
\subsection{2.1. Design principle of the microwave strip line resonator }
\begin{figure}[htbp]
\centering
\includegraphics[width=0.85\linewidth,keepaspectratio]{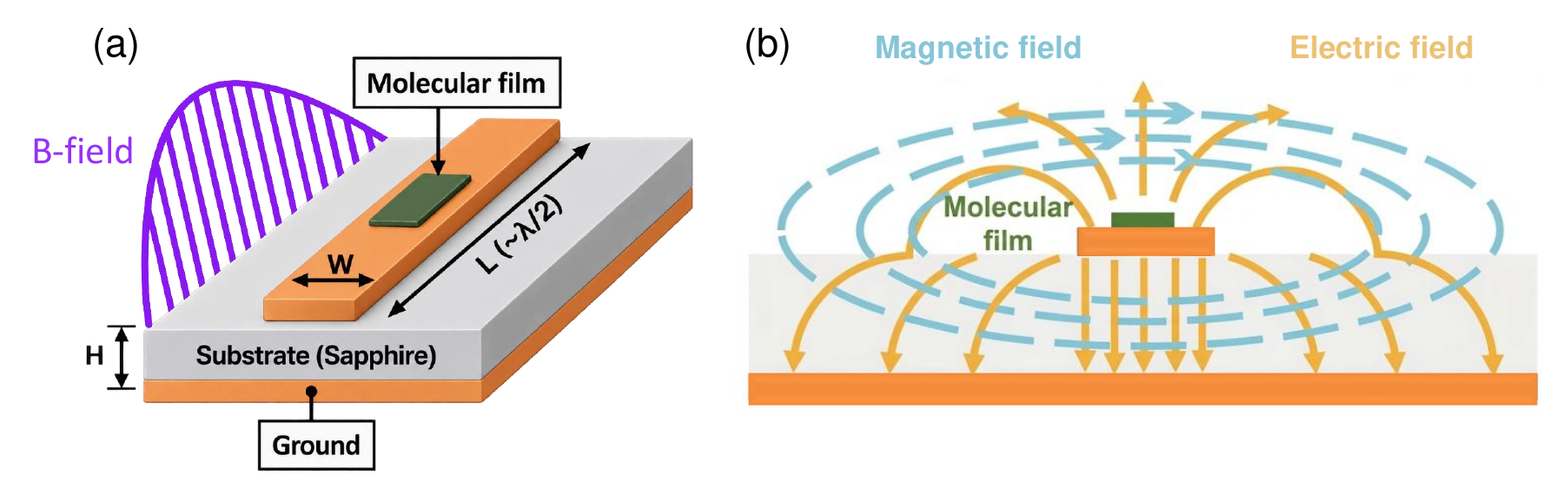}
\caption{(a) Schematic of the microstrip resonator and the molecular film grown on it. The $\lambda$/2 mode has a maximum of the microwave $B$ field at the center of the strip. (b) Cross-section of the microstrip resonator and generated microwave electromagnetic field. The light blue dashed line is the magnetic field, and the orange line is the electric field.}
\label{fig:resonator}
\end{figure}

For the measurement of spin resonance in surface-adsorbed species, we use a surface-sensitive resonator consisting of a millimeter-scale Cu microstrip fabricated on a sapphire substrate \cite{choSuppressingLongRange2026} (Fig.~\ref{fig:resonator}). The half-wavelength $\lambda/2$ microstrip resonator is fabricated by depositing a Cu strip on the top surface of a 6 $\times$ 6 $\times$ 1 mm$^{3}$ sapphire substrate. The ground plane is realized by a thin Tantalum foil mechanically pressed between the sapphire and the substrate holder.

Commercial sapphire wafers with c-plane (0001) orientation and an epitaxy-ready finish are used, with an average surface roughness R$_{a}$ < 5Å. The Cu strip is approximately 5.1 mm long, 1 mm wide, and 2–3 $\mu$m thick. These dimensions are selected to operate the resonator in the fundamental mode of an open-circuited $\lambda/2$ resonator \cite{Pozar2011}. Sapphire is selected as the dielectric substrate because of its low dissipation factor, high dielectric constant, and favorable thermal conductivity at low temperature \cite{kusunokiDielectricLossTangent2002,gallopSingleCrystalMicrowave2003}, while Cu is chosen because of its compatibility with epitaxial Cu(111) growth on c-plane sapphire \cite{leeEpitaxialGrowthCharacterization2021,knollGrowthModesEpitaxial1994}.

Based on impedance and dielectric considerations, a substrate thickness of 1 mm is adopted. Because analytical estimates provide only approximate resonance conditions, several strip lengths are empirically tested to obtain a resonance frequency near 10 GHz in the X-band. Molecular films are subsequently deposited onto the central region of the Cu strip, where the microwave magnetic field is largest in the fundamental $\lambda/2$ mode, as illustrated in Fig.~\ref{fig:resonator}.

\subsection{2.2. Fabrication and realization of Cu(111) microstrip resonators}
\begin{figure}[htbp]
\centering
\includegraphics[width=0.95\linewidth,keepaspectratio]{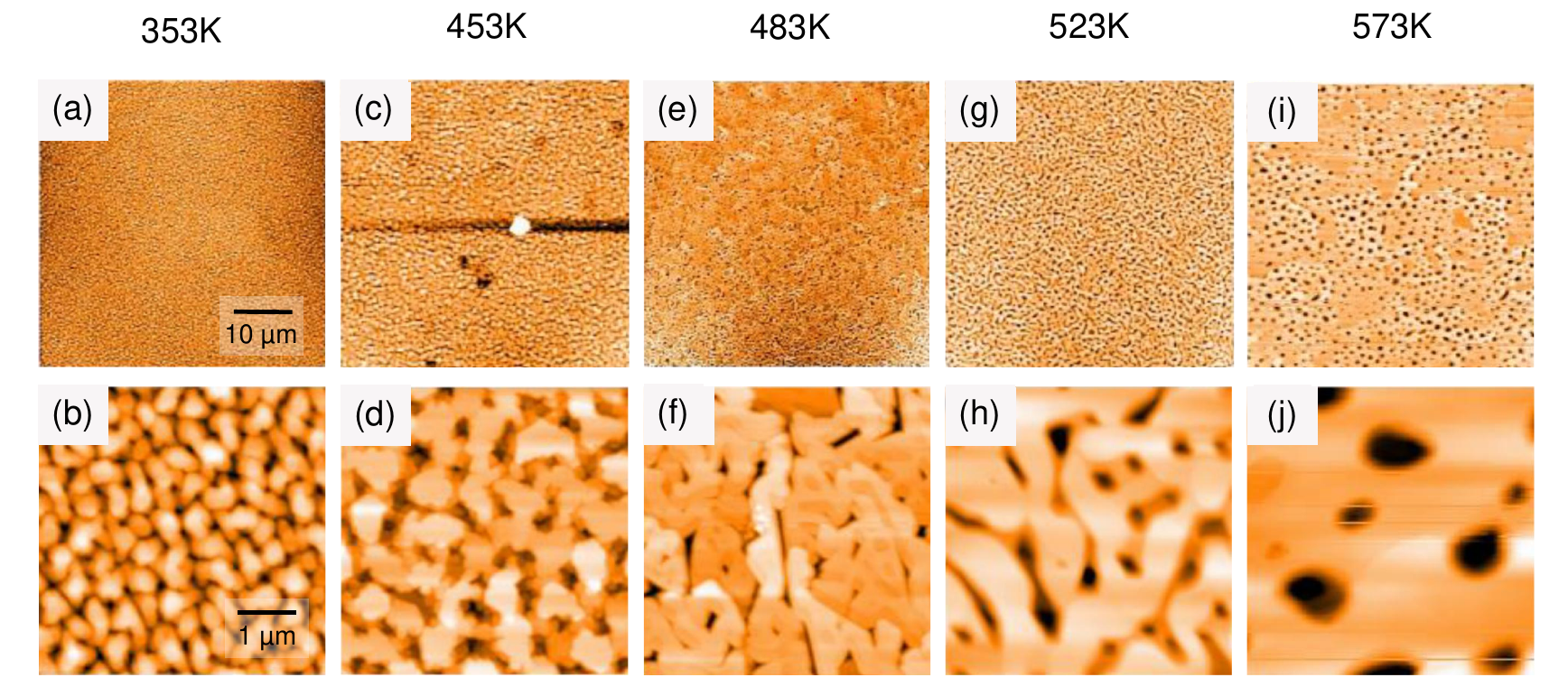}
\caption{AFM images of Cu films grown on c-plane sapphire at substrate temperatures of 353, 453, 483, 523, and 573 K, respectively. Panels (a, c, e, g, i) show large-area scans of 47.7 × 47.7 µm², while panels (b, d, f, h, j) show higher-magnification scans of 5 × 5 µm². Increasing substrate temperature promotes grain coarsening and domain elongation, accompanied by the development of interdomain depressions and pronounced surface pits at 573 K. Scale bars in the upper and lower rows correspond to 10 and 1 µm, respectively.}
\label{fig:CuAFM}
\end{figure}

Beyond the microwave design considerations discussed above, the use of microstrip resonators as substrates for ultrathin molecular films requires well-defined metallic surfaces with sufficiently large, atomically flat crystalline domains. Although epitaxial growth of Cu(111) on c-plane sapphire, \ch{Al2O3}(0001), is well established \cite{leeEpitaxialGrowthCharacterization2021,knollGrowthModesEpitaxial1994}, obtaining continuous, millimeter-scale films with high crystallinity and extended atomically flat terraces remains challenging. Here, we employ thermal evaporation as a relatively simple growth technique capable of achieving the required film quality without the need for molecular beam epitaxy. Since the substrate temperature during deposition strongly influences surface diffusion, grain growth, and coalescence \cite{chanEffectsSubstrateTemperature2006}, we first investigated the morphology of the Cu films as a function of the substrate temperature during growth.

The surface morphology of the Cu resonators was characterized by AFM. Because our AFM operates under ambient conditions, the samples were removed from the vacuum system after growth and are hereafter referred to as \textit{ex situ} samples. Although exposure to air may result in surface oxidation, the larger-scale morphology is expected to remain largely preserved, allowing the AFM measurements to provide a representative picture of the as-grown Cu films.

The AFM images reveal a pronounced evolution of the Cu surface morphology with increasing substrate temperature (Fig.~\ref{fig:CuAFM}). Without active substrate heating, the substrate temperature is approximately 353 K because of its proximity to the high-temperature Cu source. Under these conditions, the Cu film is polycrystalline and exhibits a characteristic lateral grain size of approximately 500 nm (Fig.~\ref{fig:CuAFM}a,b). Increasing the substrate temperature results in a progressive enlargement of the crystalline domains and the formation of more extended flat regions (Fig.~\ref{fig:CuAFM}c-j), consistent with enhanced surface diffusion and grain coalescence at elevated temperature  \cite{chanEffectsSubstrateTemperature2006}. Based on the balance between maximizing the lateral terrace size and limiting the depth and size of the interdomain depressions, a substrate temperature of 523 K was selected as the optimal growth condition for subsequent resonator fabrication (Fig.~\ref{fig:CuAFM}g,h).

\begin{figure}[htbp]
\centering
\includegraphics[width=\linewidth,keepaspectratio]{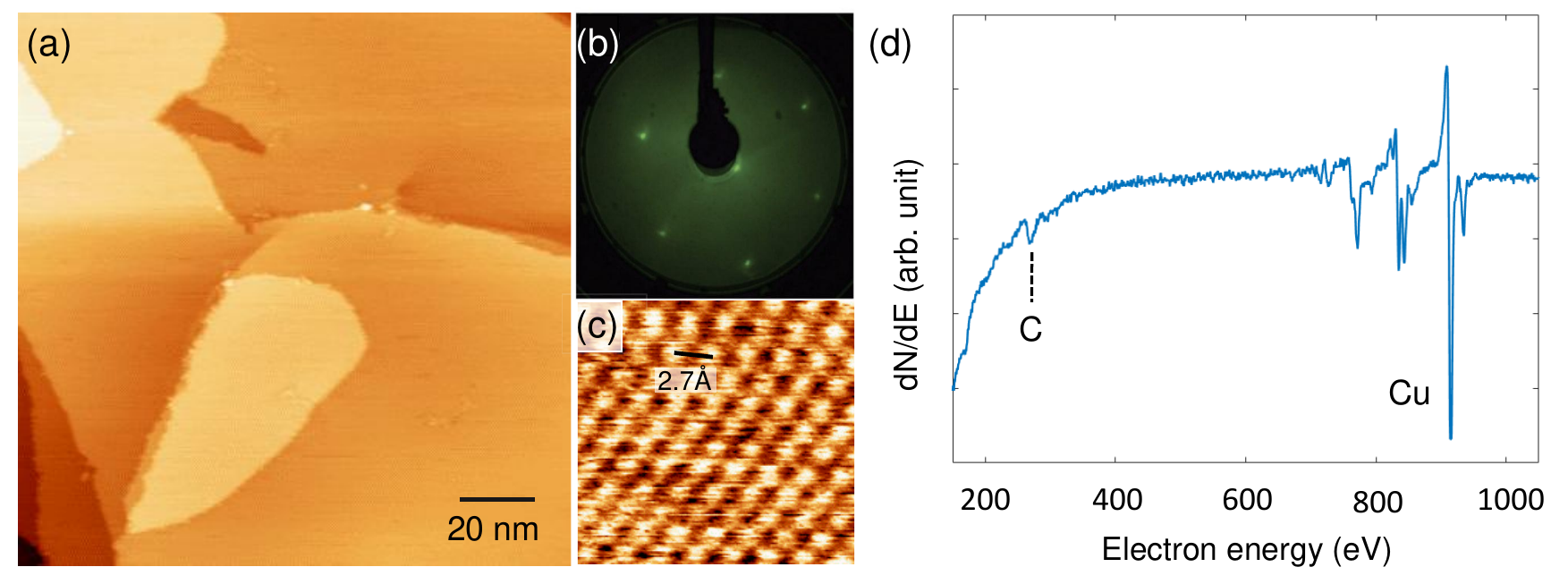}
\caption{Room-temperature \textit{in situ} characterization of the Cu(111) microstrip resonator. (a) 150 x 150 nm$^{2}$ STM image acquired at a sample bias of 1.4 V, showing extended flat terraces separated by atomic steps. (b) Hexagonal LEED pattern obtained from the Cu strip at an electron energy of 134 eV. (c) 1.55 x 1.55 nm$^{2}$ STM image acquired at a sample bias of -1 mV, resolving the atomic periodicity of the Cu(111) surface. (d) AES spectrum of the prepared Cu surface showing the characteristic Cu Auger transitions and the absence of detectable O and N contamination.}
\label{fig:CuSTM}
\end{figure}

STM measurements performed in UHV on \textit{ex situ} samples after surface preparation further resolve atomically flat terraces separated by steps of approximately 2 Å (Fig.~\ref{fig:CuSTM}a). The atomically resolved STM image (Fig.~\ref{fig:CuSTM}b) shows a surface periodicity of approximately 2.7 Å, consistent with the Cu(111) surface lattice \cite{hadaouiZincOxideCopper2024}. The crystalline quality of the optimized Cu films was further examined for both \textit{ex situ} and \textit{in situ} samples using LEED. Following surface preparation, both types of resonator exhibit a sharp hexagonal diffraction pattern characteristic of Cu(111), as shown in Fig.~\ref{fig:CuSTM}c. Together, the AFM, STM, and LEED measurements demonstrate that the optimized growth and preparation procedures reproducibly yield highly crystalline Cu(111) resonators with extended atomically ordered terraces.

The chemical composition of the prepared Cu surface was independently examined by Auger electron spectroscopy (AES). The spectrum exhibits the characteristic Cu L$_{3}$M$_{4,5}$M$_{4,5}$ Auger structure in the kinetic-energy range of approximately 940–970 eV. Within the detection sensitivity of the measurement, no O or N KLL signals are observed, while only a weak C KLL contribution remains. These measurements confirm that the surface-preparation procedure produces a predominantly clean Cu surface suitable for subsequent molecular deposition.

Although no substantial difference in surface crystallinity is observed between the prepared \textit{ex situ} and \textit{in situ} samples, the two preparation routes have markedly different effects on the microwave response of the resonator. For \textit{ex situ} resonators, which are exposed to ambient conditions before UHV preparation, the extended sputtering and annealing cycles required to recover a clean Cu(111) surface result in a pronounced reduction of the resonator quality factor (see Supporting Information). Two mechanisms may contribute to this degradation. First, exposure to air may lead to oxygen incorporation at the grain boundaries of the Cu film, which can subsequently promote CuO$_{x}$ formation during annealing. Second, prolonged or energetic sputtering can progressively reduce the Cu-film thickness. Both effects are expected to increase conductor losses and consequently decrease .

\begin{figure}[htbp]
\centering
\includegraphics[width=0.48\linewidth,keepaspectratio]{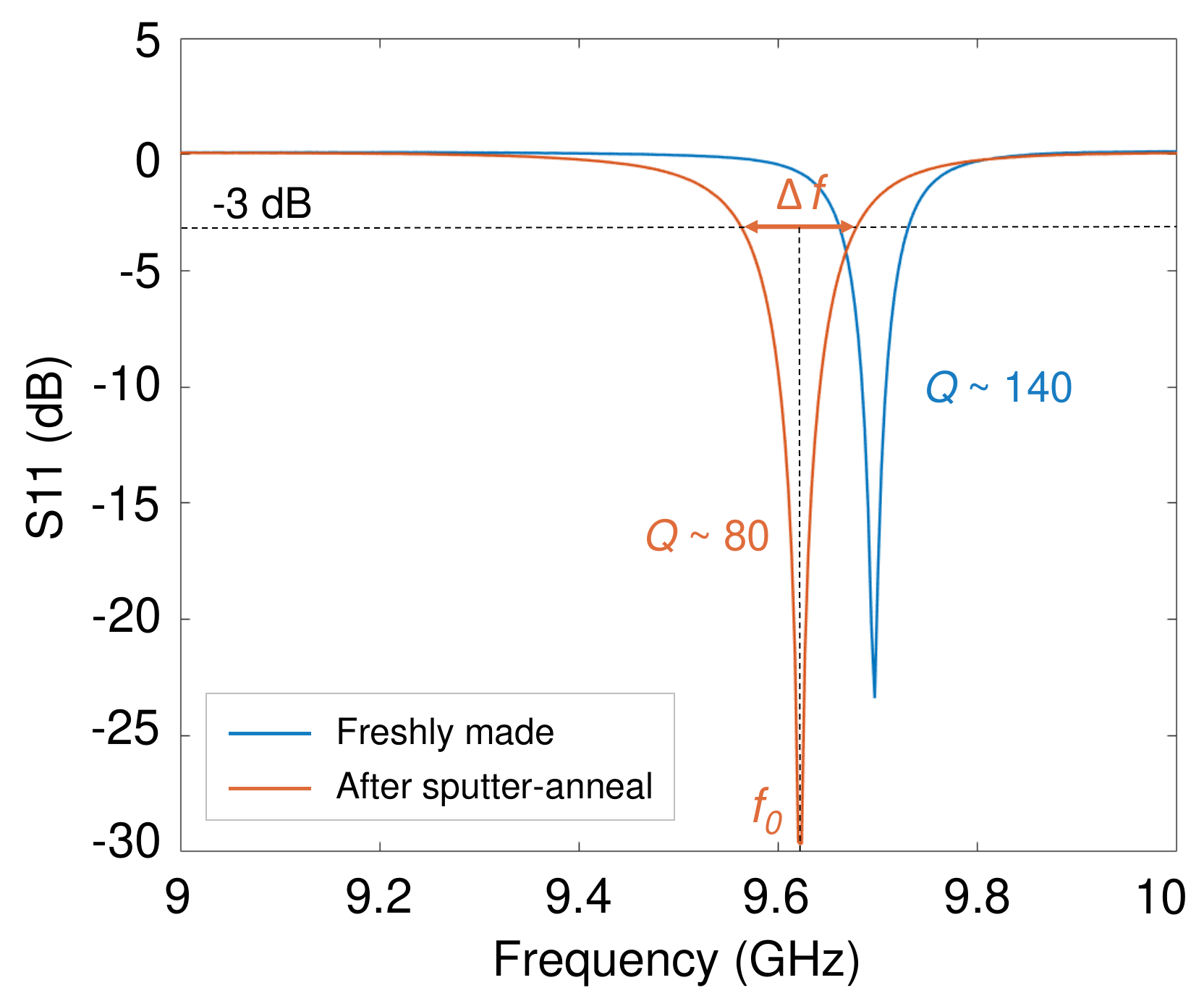}
\caption{Microwave reflection ($S_{11}$) spectra of the as-prepared Cu(111) microstrip resonator and the resonator following the optimized surface-treatment procedure, measured over the frequency range of 9--10~GHz. The spectra illustrate the influence of surface preparation on the resonance response and quality factor. The loaded quality factor is calculated as $Q_{\mathrm{L}} = f_0/\Delta f_{\mathrm{FWHM}}$, where $f_0$ is the resonant frequency and $\Delta f_{\mathrm{FWHM}}$ is the full width at half maximum of the resonance in the linear power response.}
\label{fig:tunning}
\end{figure}

The use of \textit{in situ} resonators mitigates both effects. Vacuum transfer prevents exposure of the Cu surface to air and the associated oxidation upon annealing, while the initially cleaner surface requires only a short and comparatively mild sputtering treatment to recover a well-ordered Cu(111) surface. Under these conditions, the resonators retain a quality factor of approximately 80 (Fig.~\ref{fig:tunning}), which is sufficiently high for reliable ESR measurements while maintaining a surface compatible with subsequent surface-science experiments.

\subsection{2.3. Hetero-structure (111) microstrip resonators}
To extend the range of well-defined metallic surfaces available for surface-spin studies, Ag and Au overlayers were deposited onto the optimized single-crystalline Cu(111) microstrip resonators.

\begin{figure}[htbp]
\centering
\includegraphics[width=0.98\linewidth,keepaspectratio]{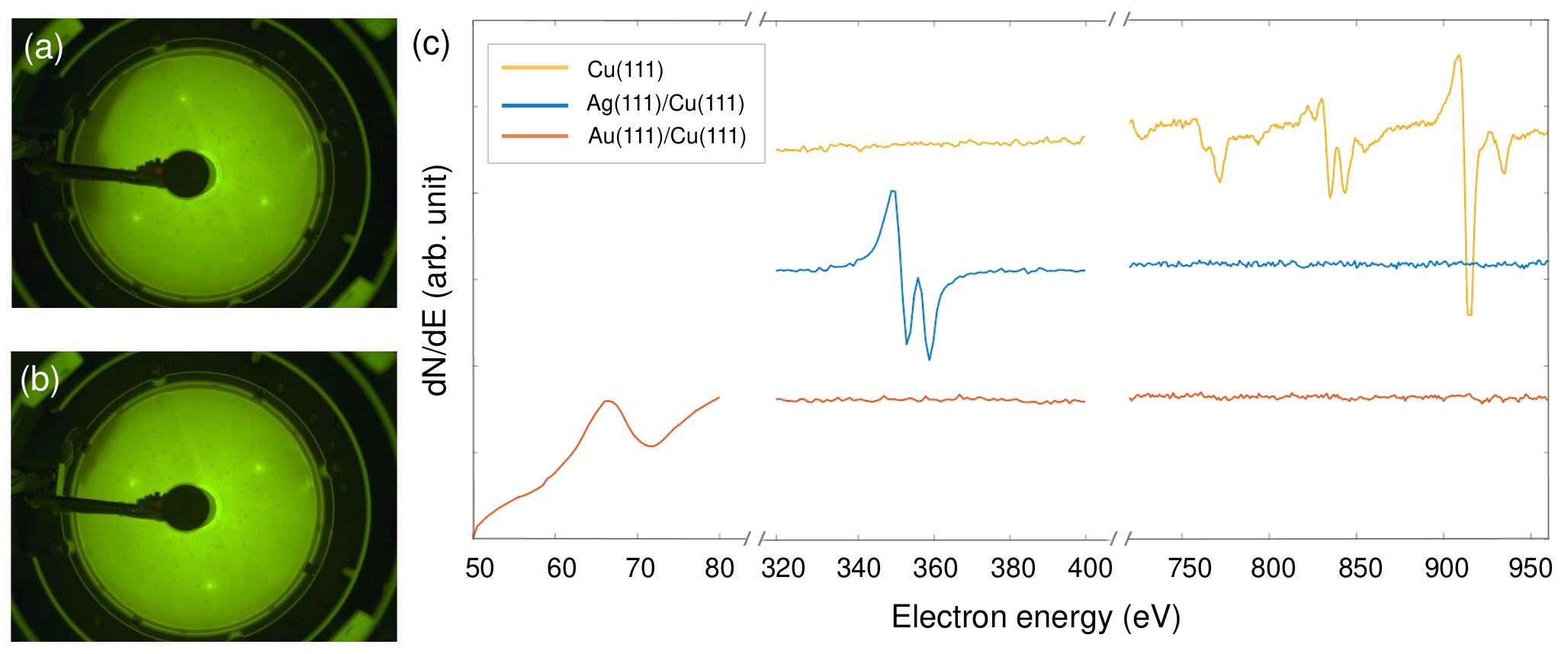}
\caption{LEED patterns of (a) Ag(111)/Cu(111) and (b) Au(111)/Cu(111) resonators, respectively. (c) AES spectra of the pristine Cu(111), Ag(111)/Cu(111), and Au(111)/Cu(111) resonators.}
\label{fig:AuAgAuger}
\end{figure}

The same vacuum-transfer strategy was used for the samples characterized by LEED and AES. After metal deposition, the resonators were transferred directly to the surface-characterization chamber without breaking vacuum followed by a short sputtering cycle before measurement. The structural order of the resulting surfaces was examined by LEED. Both Ag/Cu(111) and Au/Cu(111) exhibit sharp hexagonal diffraction patterns (Fig.~\ref{fig:AuAgAuger}a, b), consistent with the formation of well-ordered Ag(111) and Au(111) surfaces, respectively. Their chemical composition was further characterized by AES. Following deposition, the characteristic Cu Auger signal from the underlying resonator is strongly suppressed in both systems.

For Ag/Cu(111), the AES spectrum shows the characteristic Ag MNN Auger features in the 350–360 eV range, whereas Au/Cu(111) exhibits a pronounced peak near 70 eV, corresponding to the Au NOO transition (Fig.~\ref{fig:AuAgAuger}c). Together with the strong attenuation of the Cu substrate signal, these elemental signatures confirm the successful formation of Ag and Au overlayers on the Cu(111) resonators.

\begin{figure}[htbp]
\centering
\includegraphics[width=0.8\linewidth,keepaspectratio]{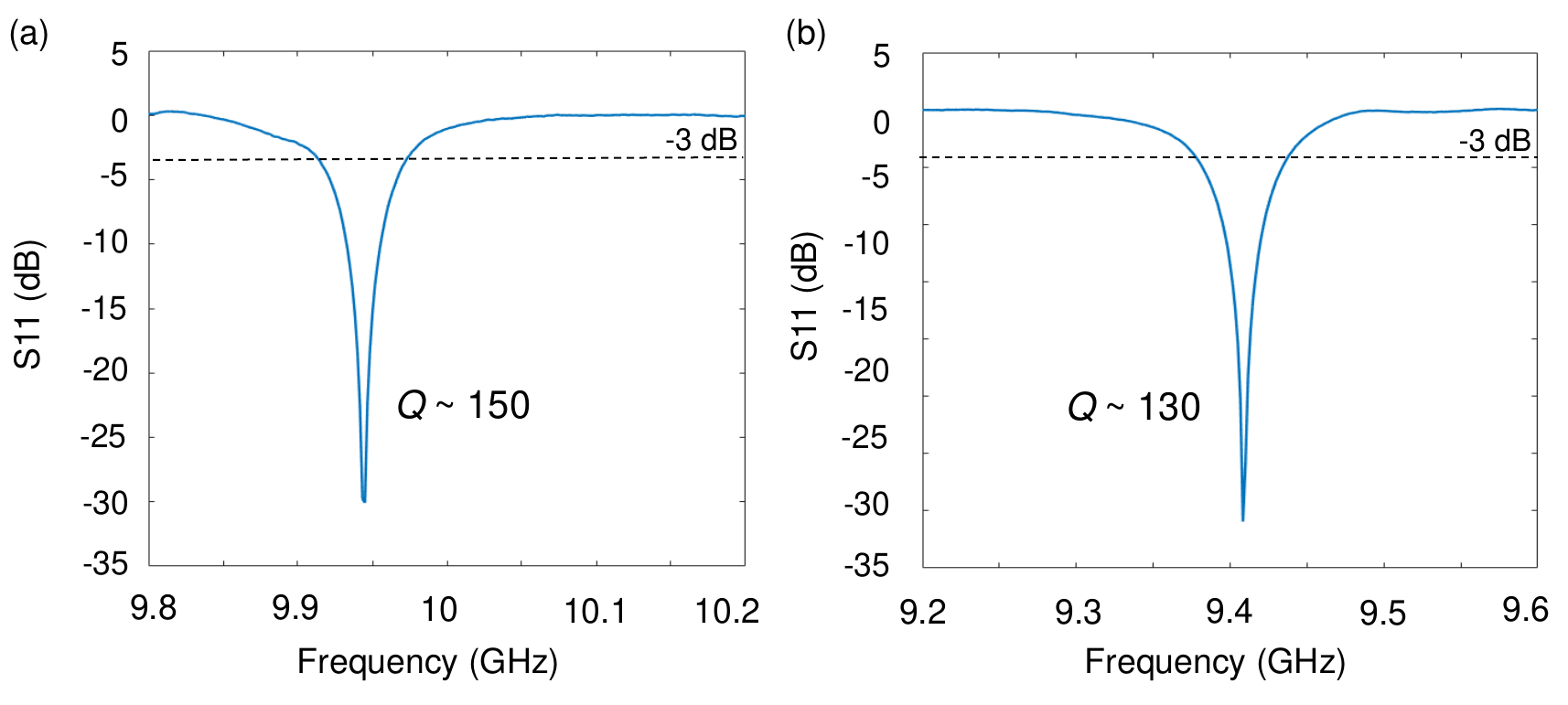}
\caption{Microwave reflection spectra of (a) Ag/Cu(111) resonator and (b) Au/Cu(111) resonator}
\label{fig:2tuning}
\end{figure}

In addition to the structural and compositional characterization, the microwave performance of the Ag/Cu(111) and Au/Cu(111) resonators was also evaluated through reflection measurements. Both resonators exhibit pronounced resonances within the X-band frequency range, with loaded quality factors of 150 and 130 (Fig.~\ref{fig:2tuning}). The well-defined resonance profiles and deep reflection minima indicate efficient microwave coupling, demonstrating that the deposition of Ag and Au overlayers is compatible with the resonator functionality. . All characterizations demonstrate that Cu(111) microstrip resonators provide a suitable platform for the preparation of structurally well-defined Ag(111) and Au(111) surfaces. This approach extends the range of controlled molecule–metal interfaces accessible to surface-sensitive ensemble ESR and enables systematic comparison of molecular spin behavior across different noble-metal environments.

\subsection{2.4. Performance in ESR characterizations}
The selection of a suitable molecular spin system to evaluate the surface-sensitive ESR performance of the resonators was guided by two main criteria. First, the molecules must be compatible with UHV deposition and sufficiently thermally stable to undergo sublimation without decomposition. Second, a spin system exhibiting a single, narrow ESR transition is desirable, as concentrating the spectral intensity into a narrow resonance facilitates the detection of small spin ensembles and provides a sensitive benchmark of resonator performance. Based on these considerations, yttrium bisphthalocyanine \ch{YPc2} was selected as a molecular spin probe \cite{suryadevaraMolecularEngineeredBiradicalsBased2023}. \ch{YPc2} consists of a diamagnetic Y$^{3+}$ ion sandwiched between two phthalocyanine ligands, with an unpaired electron ($S = 1/2$) delocalized over the ligand framework \cite{ohTailoringElectronicConfigurations2025,bolivar-pinedaSolvothermalSynthesisRare2024}. The planar phthalocyanine ligands additionally favor ordered molecular stacking in ultrathin films \cite{ohTailoringElectronicConfigurations2025,zhangBisphthalocyaninatoyttriumGrownAu1112010,zhangLowTemperatureScanningTunneling2009}. \ch{YPc2} exhibits a narrow ESR resonance, with a reported linewidth of approximately 5 G at 104.8 GHz and 5 K \cite{komijaniRadicallanthanideFerromagneticInteraction2018a}. Furthermore, pulsed ESR measurements on \ch{YPc2} powders have been demonstrated at room temperature \cite{boudalisRoomtemperatureSpinNutations2021}, highlighting its potential for coherent spin studies.

To investigate the influence of the metallic interface on the molecular ESR response, four surface configurations were examined: \textit{ex situ}-prepared Cu(111), \textit{in situ}-prepared Cu(111), Ag(111)/Cu(111), and Au(111)/Cu(111). For each configuration, CW ESR spectra were acquired at room temperature before and after the deposition of approximately 10 monolayers (ML) of \ch{YPc2}. This comparative approach enables the identification of molecular spin resonances by distinguishing them from background contributions, including those originating from magnetic impurities in the sapphire substrate. To account for variations in microwave frequency associated with individual resonator tuning conditions, the spectra are presented as a function of the magnetic field offset, $\Delta B = B - hf/(2\mu_{\mathrm{B}})$, where 0~G corresponds to $g = 2$, close to the free-electron $g$-factor ($g_{\mathrm{e}} \approx 2.002319$). This representation establishes a common reference for comparing resonance positions and lineshapes across different metallic interfaces while preserving intrinsic deviations from $g = 2$.

\begin{figure}[htbp]
\centering
\includegraphics[width=0.8\linewidth,keepaspectratio]{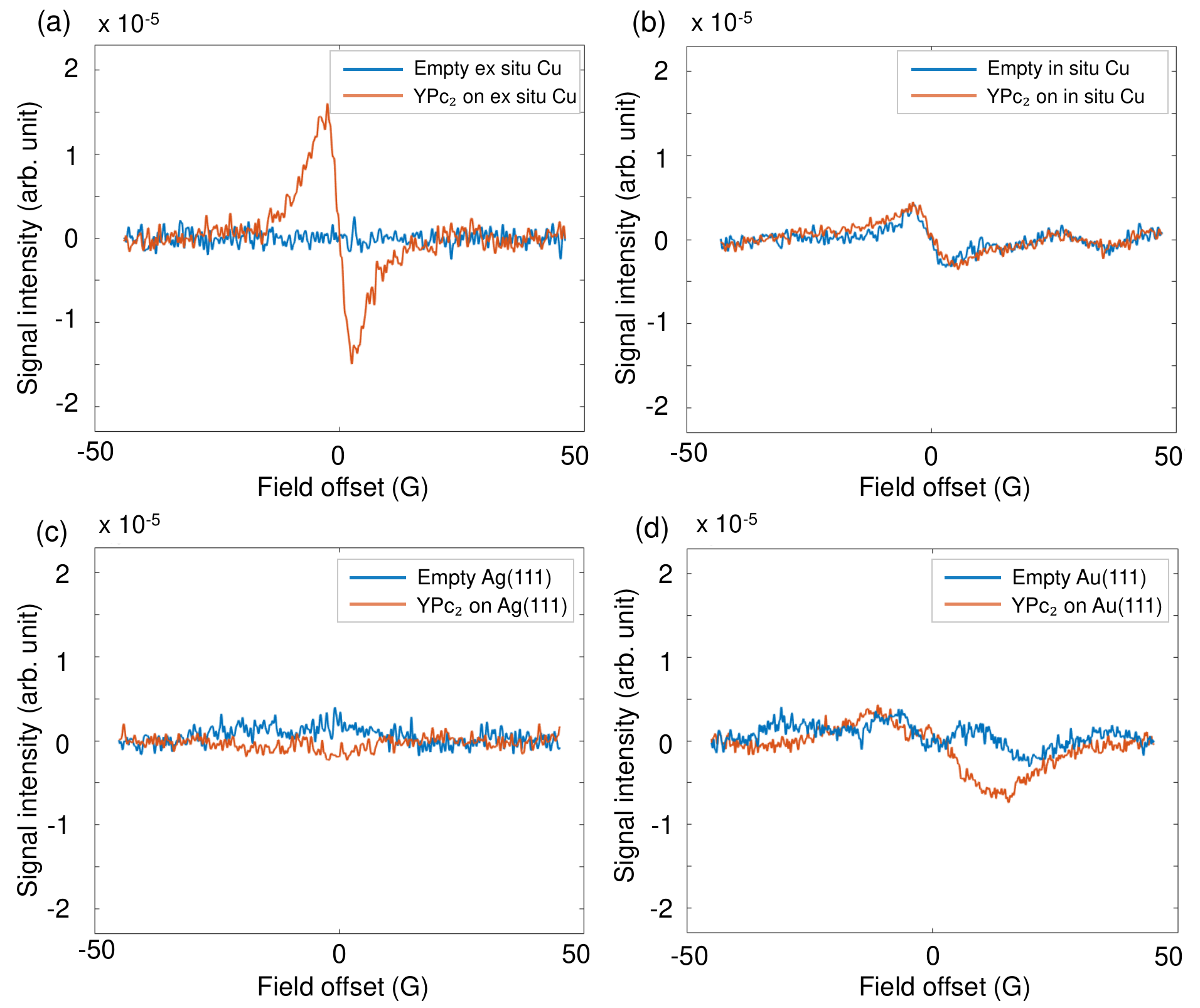}
\caption{ESR mesurements of 10ML \ch{YPc2} on different substrate: (a) \textit{ex situ} prepared Cu(111), (b) \textit{in situ} prepared Cu(111), (c) Ag(111)/Cu(111), (d) Au(111)/Cu(111)}
\label{fig:ESR}
\end{figure}

For \ch{YPc2} deposited on the \textit{ex situ}-prepared Cu(111)
resonator, a single ESR resonance was observed with a signal-to-noise
ratio of approximately 10 (Fig.~\ref{fig:ESR}a), consistent with
previous measurements on this system \cite{choContinuouswavePulsedXband2024}. In contrast, no distinct molecular ESR resonance was detected for \ch{YPc2} deposited directly onto the clean \textit{in situ}-prepared Cu(111) surface (Fig.~\ref{fig:ESR}b). A weak resonance-like feature near $g = 2$ is present in both spectra acquired before and after molecular deposition, suggesting that it arises from background contributions, potentially associated with paramagnetic impurities or defects in the sapphire substrate. The absence of an additional resonance upon molecular deposition suggests a pronounced suppression of the detectable molecular ESR response at the clean Cu(111) interface
under the present experimental conditions. As discussed in \cite{choSuppressingLongRange2026}, this suppression is attributed primarily to the diffusion of Cu atoms into the molecular layer, which can disrupt the paramagnetic state of \ch{YPc2}. The ESR response observed on the \textit{ex situ}-prepared resonator may instead be associated with the presence of an oxide-derived interfacial layer formed during ambient exposure. Such a layer could inhibit Cu diffusion into the molecular film and thereby help preserve the molecular spin state. However, the oxide layer can also hinder ordered molecular stacking. This limitation can be addressed by introducing a diamagnetic ZnPc buffer layer between \ch{YPc2} and Cu(111), providing an alternative route to molecular decoupling while promoting more ordered film growth \cite{ohTailoringElectronicConfigurations2025,choSuppressingLongRange2026}.

Having established the contrasting ESR responses of \ch{YPc2} on clean and oxidized Cu surfaces, we next investigated whether replacing the Cu surface with Ag(111) or Au(111) could mitigate the interfacial processes responsible for spin quenching. The results reveal a pronounced dependence on the metallic substrate. No detectable ESR signal was obtained for \ch{YPc2} deposited on Ag(111)/Cu(111), even for comparatively thick molecular films (Fig.~\ref{fig:ESR}c). This observation suggests that Ag, similarly to Cu, can strongly perturb the molecular spin state. Interdiffusion of Ag atoms into the \ch{YPc2} layer represents a possible explanation, consistent with density-functional-theory (DFT) calculations showing that interstitial Ag atoms quench the \ch{YPc2} radical in the same way as Cu \cite{choSuppressingLongRange2026}.

In contrast, \ch{YPc2} deposited on Au(111)/Cu(111) exhibits a clear ESR resonance (Fig.~\ref{fig:ESR}d), although its linewidth broadens substantially to approximately 20 G. Unlike Cu(111) and Ag(111), the Au(111) surface therefore allows the molecular paramagnetic state to remain detectable, consistent with previous scanning tunneling microscopy observations of Kondo behavior in this system \cite{barhoumiScreening4felectronSpin2019}. The pronounced linewidth broadening may indicate enhanced electronic coupling between the molecular spin and the conduction electrons of the metallic substrate. However, the microscopic origin of this broadening has not yet been conclusively established. The absence of comparable broadening on oxidized Cu or ZnPc-buffered Cu is consistent with weaker electronic coupling across these interfaces.

Together, these measurements demonstrate the strong sensitivity of the \ch{YPc2} ESR response to the underlying metallic interface. While direct deposition on clean Cu(111) and Ag(111) suppresses the detectable resonance, Au(111) preserves an observable molecular spin signal, albeit with substantial linewidth broadening. These findings highlight the importance of controlling both atomic interdiffusion and electronic coupling when integrating molecular spin systems with metallic substrates. A detailed microscopic investigation of these interface-dependent effects is presented separately in \cite{choSuppressingLongRange2026}.

\section{3. Conclusions}
\noindent We have developed half-wavelength ($\lambda/2$) microstrip resonators with single-crystalline metal surfaces for Surface-Ensemble ESR, combining surface-sensitive spin detection with UHV preparation and characterization. Starting from epitaxial Cu(111) resonators, we extended the platform to Ag(111) and Au(111) surfaces, enabling control over the metallic environment of adsorbed molecular spins. Surface characterization by AFM, STM, LEED, and AES confirms the formation of well-ordered crystalline surfaces with extended atomically flat terraces. Microwave reflection ($S_{11}$) measurements demonstrate X-band operation, with resonator quality factors of approximately 80 retained following {\textit{in situ}surface preparation, providing sufficient sensitivity for ESR measurements of ultrathin molecular films.
ESR measurements of \ch{YPc2} deposited on different surface configurations demonstrate the ability of the platform to probe molecular spin ensembles in distinct interfacial environments. More broadly, the combination of controlled surface crystallinity, molecular deposition, interface engineering, and ESR detection opens opportunities for investigating interfacial effects on the spin properties of molecular and low-dimensional systems, including hybrid molecule–metal heterostructures \cite{choSuppressingLongRange2026}.

\section{4. Experimental Methods}
Epitaxial growth of Cu(111) on c-plane sapphire, \ch{Al2O3}(0001), is well established \cite{leeEpitaxialGrowthCharacterization2021,knollGrowthModesEpitaxial1994}; however, obtaining continuous, millimeter-scale films with high crystallinity and atomically flat terraces remains challenging. In particular, the substrate temperature during deposition strongly influences surface diffusion, grain growth, and coalescence and therefore determines the final morphology and crystalline quality of the Cu film \cite{chanEffectsSubstrateTemperature2006}.

Cu(111) films were grown by thermal evaporation, which provides sufficient control over the required film quality without the need for molecular beam epitaxy. Cu was evaporated using a K-cell evaporator operated at approximately 1250 $^\circ$C under a base pressure of approximately $10^{-7}$ Torr, while the sapphire substrate was maintained at 250$^\circ$C to promote epitaxial growth and surface diffusion. To obtain resonators with Ag(111) and Au(111) surface, we proceed with growing Ag or Au on top of the Cu(111) film. Silver was evaporated with K-cell evaporator at the temperature of 950$^\circ$C while gold at the 1050$^\circ$C. In both cases, we kept the substrate at room temperature to prevent intermixing between Cu and other noble metals.

Following deposition, the resonators were transferred to an UHV preparation chamber with a base pressure in the $10^{-10}$ Torr range. The system provides facilities for metal and molecular deposition, film-thickness calibration using a quartz crystal microbalance, Ar sputtering, annealing, and vacuum sample transfer. Depending on the experimental protocol, resonators were either exposed to ambient conditions before UHV preparation (\textit{ex situ}) or transferred under vacuum using a vacuum suitcase (\textit{in situ}).

For \textit{ex situ}-prepared resonators, repeated sputter–anneal cycles were performed to remove surface contamination and recover an ordered Cu(111) surface. The preparation procedure consisted of three cycles of 30 min Ar sputtering at a beam energy of 1 keV and an Ar pressure of 1· 10$^{-5}$ Torr, followed by 30 min of annealing at 400$^\circ$C. For \textit{in situ}-prepared resonators, a short sputtering treatment at 0.8 keV and an Ar pressure of  5· 10$^{-6}$ Torr of approximately 5 min without subsequent annealing was sufficient to produce a clean and ordered Cu(111) surface,

For the molecular-film experiments, \ch{YPc2} was deposited directly onto the metal surface. Thin films of \ch{YPc2} were deposited by vacuum sublimation at source temperatures of 350$^\circ$C. During deposition, the microstrip resonator was positioned beneath a mask that restricted molecular deposition to an approximately 1.5 x 1 mm$^{2}$ area in the central region of the strip.
The prepared surfaces were characterized \textit{in situ} by LEED, AES and STM. LEED and AES were used to evaluate the surface crystallinity and chemical composition, respectively. These measurements were performed in the characterization chamber at a base pressure of approximately 10$^{-7}$ Torr. STM was employed to provide complementary real-space characterization of the surface morphology and local structure. The measurements were performed \textit{in situ}, allowing the prepared surfaces to be examined without exposure to ambient conditions. STM imaging was used to assess the surface quality, including the formation of atomically flat terraces and the morphology of the deposited metallic and molecular layers.

The microwave response of the resonator was characterized by measuring the input reflection coefficient, $S_{11}$, using a VNA. Prior to the measurements, the transmission line was calibrated up to the final connection to the resonator to minimize contributions from the microwave circuitry. The resulting $S_{11}$ spectra were used to determine the resonance frequency, optimize the resonator tuning, and extract the quality factor $Q$.

CW ESR measurements were performed at room temperature in the X-band frequency range of 8–10 GHz. During the measurements, the static magnetic field was swept up to approximately 350 mT while monitoring the microwave response of the resonator. Unless otherwise stated, the ESR spectra were acquired using a single magnetic-field scan.

\section*{Acknowledgements}

This work was supported by the Insitute for Basic Science (Grant No. IBS-R027-D1). The authors thank Andreas J. Heinrich for helpful discussions.

\section*{Supporting information}

The Supporting Information (sputter--anneal condition optimization) is appended at the end of this document.

\bibliographystyle{achemso}
\bibliography{references}

\clearpage
\setcounter{figure}{0}
\setcounter{table}{0}
\renewcommand{\thefigure}{S\arabic{figure}}
\renewcommand{\thetable}{S\arabic{table}}
\renewcommand{\theHfigure}{S\arabic{figure}}
\renewcommand{\theHtable}{S\arabic{table}}
\section*{Supporting Information: Sputter-anneal condition optimization}

The initial surface-preparation protocol consisted of three cycles of Ar$^+$ sputtering for 30~min followed by annealing for 30~min, using an Ar pressure of $1\times10^{-5}$~Torr, an acceleration voltage of 1~kV, and an annealing temperature of $400\,^{\circ}\mathrm{C}$. Although a well-defined LEED pattern was obtained (Fig.~\ref{fig:supporting}a), resonator~1 exhibited a substantial degradation in its microwave performance compared with the freshly fabricated reference ($Q \simeq 140$). The post-treatment reflection spectrum displayed a less pronounced resonance and additional spectral features (Fig.~\ref{fig:supporting}d). Two possible mechanisms may account for this degradation. First, exposure to ambient conditions may facilitate oxygen incorporation along the grain boundaries of the Cu film, potentially promoting the formation of CuO$_x$ during subsequent annealing. Second, prolonged and energetic ion sputtering may progressively reduce the effective thickness of the Cu film. Both mechanisms could contribute to increased conductor losses and, consequently, a reduction in the quality factor.

To mitigate this degradation, a less aggressive surface-preparation protocol was investigated using resonator~2, with an Ar pressure of $1\times10^{-6}$~Torr, an acceleration voltage of 0.6~kV, and an annealing temperature of $300\,^{\circ}\mathrm{C}$. Under these conditions, additional diffraction spots forming an approximately triangular arrangement were observed (Fig.~\ref{fig:supporting}b). Following further treatment of the same resonator at an Ar pressure of $5\times10^{-6}$~Torr and an acceleration voltage of 0.8~kV, while maintaining the annealing temperature at $300\,^{\circ}\mathrm{C}$, these additional diffraction spots disappeared (Fig.~\ref{fig:supporting}c). The resulting surface exhibited a satisfactory LEED pattern while retaining a quality factor of approximately 80 (Fig.~\ref{fig:supporting}d). These observations suggest that the surface structure and cleaning efficiency are sensitive to the sputtering conditions. However, the simultaneous variations in Ar pressure and acceleration voltage, together with the cumulative treatment history, preclude an unambiguous determination of their individual effects. Therefore, no specific crystallographic phase is assigned to the additional diffraction spots.

The investigated conditions and observations are summarized in Table~\ref{tab:si_Q_conditions}.

\begin{table}[htbp]
\centering\small
\caption{Comparison of the investigated sputter--anneal conditions. Each protocol comprised three cycles of 30~min sputtering and 30~min annealing. A dash indicates that a numerical post-treatment $Q$ was not reported. The freshly fabricated reference had $Q\simeq140$. The two treatments of resonator~2 were sequential.}
\label{tab:si_Q_conditions}
\begin{tabular}{@{}lccc p{0.28\linewidth}c@{}}
\toprule
Device & $p_{\mathrm{Ar}}$ (Torr) & $V$ (kV) & $T$ ($^{\circ}$C) & LEED observation & $Q$ \\
\midrule
1 & $1\times10^{-5}$ & 1.0 & 400 & Well-defined pattern & Significantly reduced \\
2 & $1\times10^{-6}$ & 0.6 & 300 & Extra triangular spots & -- \\
2 & $5\times10^{-6}$ & 0.8 & 300 & Extra spots absent & $\sim80$ \\
\bottomrule
\end{tabular}

\end{table}

\begin{figure}[htbp]
\centering
\includegraphics[width=0.76\linewidth,keepaspectratio]{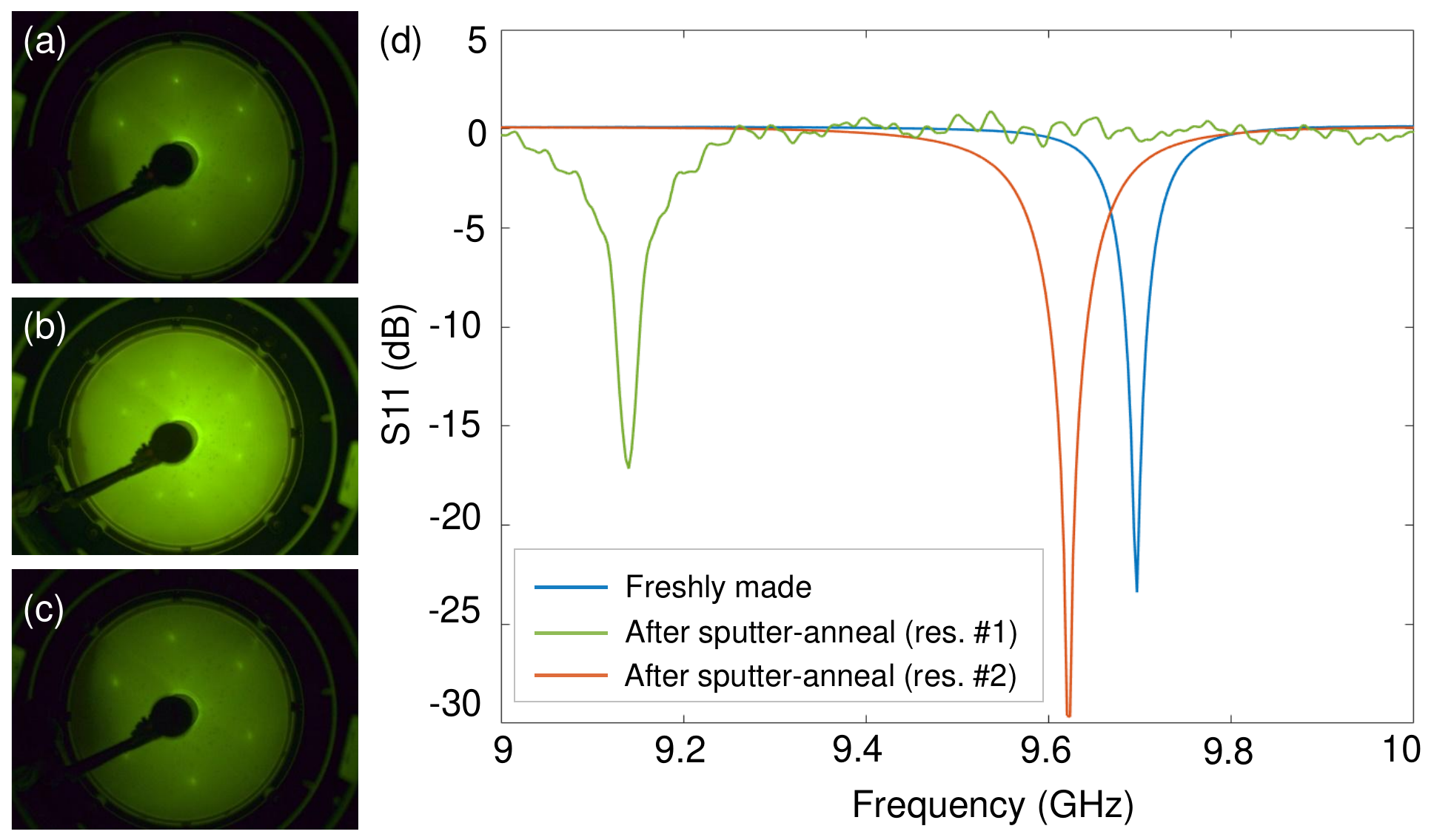}
\caption{LEED patterns of (a) resonator number 1, (b, c) resonator number 2 after sputtering annealing condition (summarized in Table~\ref{tab:si_Q_conditions}), (d) Microwave reflection ($S_{11}$) spectra of the as-prepared Cu(111) microstrip resonator and the resonators number 1 and 2 following surface-treatment procedure}
\label{fig:supporting}
\end{figure}

Among the investigated preparation conditions, an Ar pressure of $5\times10^{-6}$~Torr, an acceleration voltage of 0.8~kV, and an annealing temperature of $300\,^{\circ}\mathrm{C}$ provided the best compromise between surface crystalline order and microwave performance. This protocol was therefore selected for subsequent experiments, ensuring sufficient surface quality for molecular deposition while maintaining a quality factor suitable for surface-sensitive ESR measurements.

\end{document}